# Crystallographic disorder as a learning resource for molecular crystals

Wen-Lin Luo, Cheng-Hui Li*

chli@nju.edu.cn

State Key Laboratory of Coordination Chemistry, School of Chemistry, Nanjing University, Nanjing 210023, P. R. China

## Abstract

Crystallographic disorder is a common feature in crystalline materials. Of the 1,413,222 entries in CSD version 2025.3, 394,800 (27.9%) are reported to exhibit disorder. However, disordered structures are often excluded from structure-based machine-learning datasets because many standard representations require a single, fully specified set of atomic positions. Herein, we curate 191,474 disorder assemblies from 126,135 Cambridge Structural Database entries and develop DisorderNet to learn from this resource. The model predicts occupancies with a mean absolute error of 0.0758 and identifies the dominant conformer with 86.0% accuracy. Without retraining, it ranks environments favouring alternative conformers in ordered crystals, reaching 94.1% top-ranked accuracy with experimental conformers and 85.1% with generated conformers in known packings. Disorder-derived pretraining also improves volumetric thermal-expansion prediction and reduces labelled-data requirements. Screening 24,840 ordered crystals prioritizes compounds with additional documented disorder or polymorphism, including rigid molecules overlooked by a bond-flexibility descriptor. With DisorderNet, crystallographic disorder can thus provide transferable supervision for conformational selection, crystal-property prediction and the prioritization of structurally diverse molecular solids.

# 1. Introduction

Molecular crystals lie at the heart of modern medicines, organic electronics and functional materials. Their properties depend on both molecular structure and the way molecules pack in three dimensions. The same compound can form different polymorphs, while salts, solvates and cocrystals offer further ways to change the chemical environment of a molecule[1,2]. In medicines, changes in crystal form can affect solubility, stability and drug performance. The case of Ritonavir illustrates how an unexpected change in crystal form can disrupt drug manufacture[3]. In organic materials, molecular packing also affects charge transport and light emission[4,5]. Many molecular crystals allow local changes in molecular shape, orientation and position. These degrees of freedom are closely related to thermal expansion and transitions between solid forms[6-8]. Even molecules with limited internal flexibility can adopt different arrangements within a crystal. Understanding how crystal environments control molecular preferences and collective structural changes is therefore a central goal in chemistry and materials science. It also provides a basis for the design of molecular solids with useful and reliable properties.

Predicting molecular behaviour in crystals is difficult because molecular shape and crystal packing are closely linked. A conformation favoured by an isolated molecule may become less favourable inside a crystal. Changes in intramolecular energy must be considered alongside hydrogen bonds, aromatic contacts and other intermolecular interactions[2,9]. The energy differences between many polymorphs are only a few kilojoules per mole, and vibrational contributions can change their relative stability with temperature[10,11]. Moreover, crystal contacts rarely act alone. Changing a solvent, counterion or molecular partner can affect several interactions and lead to a different packing arrangement. On the other hand, there is a major gap in the available structural data. Ordered entries in the Cambridge Structural Database (CSD) generally describe a single resolved structure under a given set of experimental conditions[12]. Although comparisons across different crystal structures can reveal structural trends[13], an individual ordered structure does not directly record alternative arrangements at the same molecular site. Learning how molecules respond to different crystal environments therefore requires experimental information beyond their observed ground-state or dominant structures.

Current approaches combine physical calculations and machine learning. Crystal structure prediction searches possible packings and ranks them by energy, but molecular flexibility and finite-temperature effects remain challenging[14,15]. Geometric deep learning and large calculated datasets, including Open Molecular Crystals 2025, offer new ways to explore crystal structures and their energies[16,17]. However, many standard representations require a single, fully specified set of atomic positions and cannot directly encode alternative configurations and their partial occupancies. Therefore, disordered structures are often excluded from structure-based machine-learning datasets[18]. These disordered structures, accounts 27.9% of the 1,413,222 entries in CSD version 2025.3, will be a rich experimental resource for connecting molecular structure with the behaviour of crystalline materials if they can be learned by machine. Earlier studies have examined disordered molecular crystals using experiments and calculations[19]. Recent work has classified disorder in inorganic crystals[20,21] and used graph neural networks to identify crystallographic errors[22]. However, whether such information can be learned at scale and transferred to ordered molecular crystals remains largely unexplored.

Here, we show that crystallographic disorder can serve as an experimental learning resource for molecular crystals. We assemble 191,474 groups of atom-aligned alternatives from 126,135 CSD entries, together with their occupancies and crystal environments. From this resource, we develop DisorderNet, a family of three-dimensional graph neural networks. The paired model compares aligned atoms to predict relative occupancies. It achieves a mean absolute error of 0.0758 and identifies the dominant conformer with 86.0% accuracy. Without further training, it ranks known crystal environments by their preference for alternative conformers across salts, solvates, cocrystals and metal complexes. Separate models use single structures to improve thermal-expansion prediction, including when only limited property data are available. We also screen 24,840 ordered crystals to prioritize compounds with additional recorded disorder or polymorphism. These include rigid molecules missed by a simple measure of bond flexibility. Together, these results indicate that molecular geometry and surrounding packing provide complementary information about relative occupancies. More broadly, reclaiming the vast fraction of experimental crystal structures previously discarded for disorder shifts structural chemistry beyond single static snapshots, offering crystallographers a powerful way to realize the full scientific value of disorder refinement and equipping chemists to accelerate rational crystal engineering, drug solid-form discovery and responsive material design.

# 2. Results and Discussion

## 2.1 Learning from crystallographic disorder

Crystallographic disorder provides a large experimental record of alternative molecular arrangements in solids. Among the 1,413,222 entries in CSD 2025.3, 394,800 (27.9%) contain reported disorder in three-dimensional structures (Supplementary Figs. 1–3 and Supplementary Tables 1–2). From non-polymeric crystals with resolved alternative configurations and matching heavy-atom connectivity, we extract 191,474 disorder assemblies across 126,135 crystal structures. These structures cover organic and metal-containing compounds, including host molecules, ligands, solvents and ions. Within a disorder assembly, alternative configurations are described by refined occupancies, $p_{\mathrm{A}}$ and $p_{\mathrm{B}}$. Their relative populations define an apparent preference, $\Delta G_{\mathrm{APP}} = RTln(\frac{p_A}{p_B})$. Most assemblies (97.5%) contain two alternative states. Selecting single-assembly binary pairs that meet the geometric and structural criteria yields 74,567 examples. These examples span aromatic rings, alkyl chains, ligands, $CF_3$ groups, tert-butyl groups and solvent molecules. The major occupancies range from 0.50 to 0.98, with a median of 0.617, providing a broad experimental record of structural competition.

The alternative configurations are treated as two equally valid inputs, regardless of their experimental occupancies. Their order is randomized during learning, and exchanging the two configurations reverses the predicted preference while exchanging their predicted occupancies. The refined occupancies describe apparent structural preferences and may reflect static disorder, dynamic motion or crystallographic refinement[23-25]. Under equilibrium conditions, $\Delta G_{\mathrm{app}}$ corresponds to the effective free-energy difference $G_{\mathrm{B}} - G_{\mathrm{A}}$. To examine how structural information contributes to occupancy prediction, we also evaluate pairs with closely matched bond-length deviations. Crystal families, publications and molecular graphs are used to group related structures, leaving 7,428 conformer pairs across 5,995 independent groups for testing.

We develop DisorderNet to learn from both paired conformers and single crystal structures (**Fig. 1**). All three models use periodic crystal environments and three-dimensional equivariant blocks based on PaiNN[26]. In the paired model, conformers A and B are encoded within the same surrounding crystal environment using shared weights. Atom-wise feature differences describe local changes between the two configurations. These features, together with temperature, are used to predict their relative occupancies. The other two models learn from single crystal structures. The disorder predictor learns the locations and distributions of alternative atomic positions, with additional guidance from the paired model. The crystal encoder combines geometric learning with atom-level disorder information to support property prediction. Together, these models allow crystallographic disorder to be used for both conformational comparison and the study of ordinary ordered crystals.

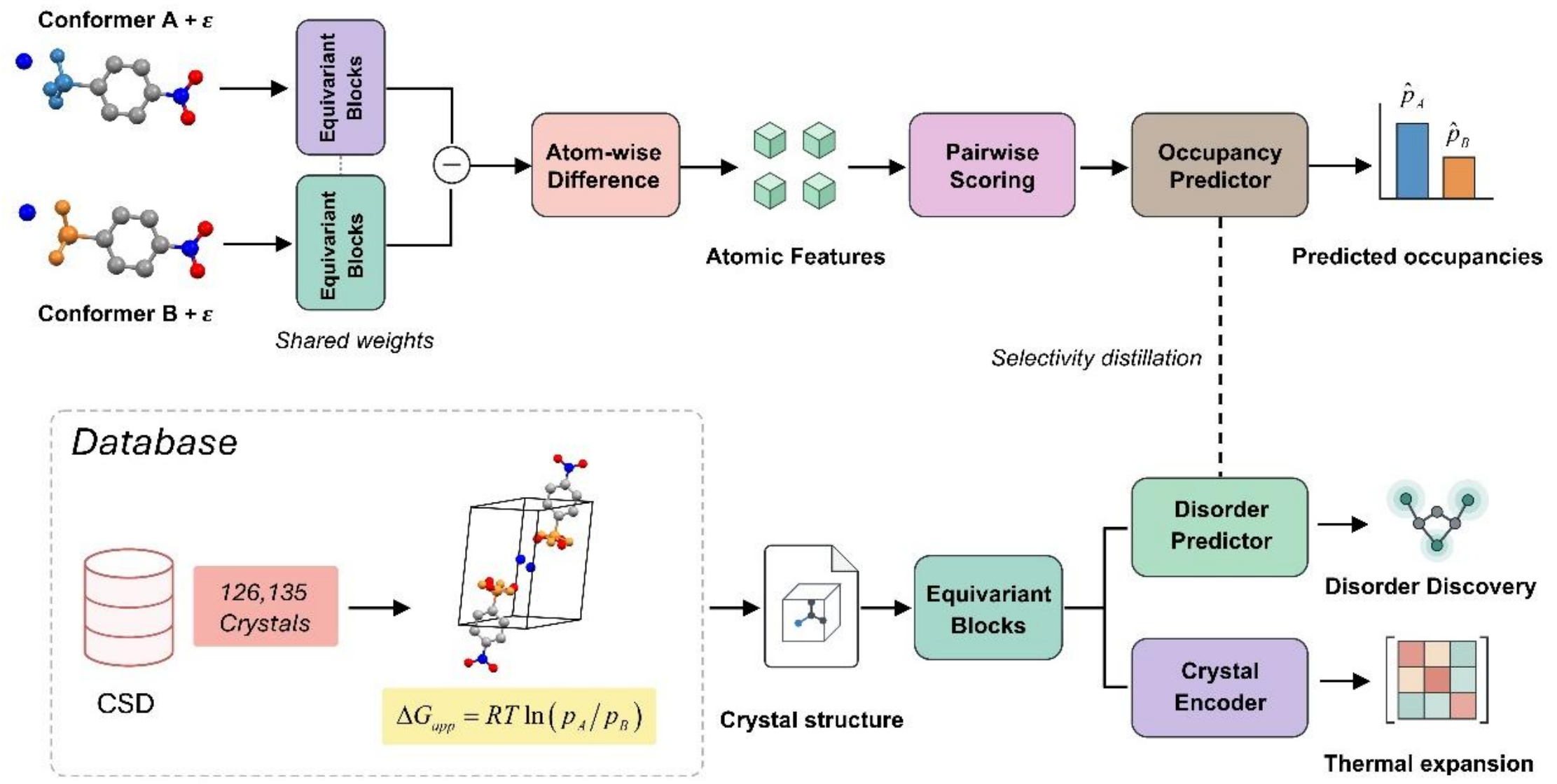

**Fig. 1 | Design of DisorderNet.** A total of 191,474 experimental disorder assemblies are extracted from 126,135 crystal structures in the Cambridge Structural Database (CSD). Two competing conformers and their surrounding crystal environments are encoded by equivariant blocks with shared weights. Atom-wise feature differences are used to predict relative conformer occupancies through antisymmetric pairwise scoring. Experimental occupancies also define an apparent free-energy difference, $\Delta G_{\mathrm{app}} = RT\ln(p_{\mathrm{A}}/p_{\mathrm{B}})$. Two separate single-structure models learn from crystallographic disorder through selectivity distillation and joint geometry–disorder pretraining, enabling the prediction of local disorder propensity and material properties such as thermal expansion.

## 2.2 Predicting occupancies from molecular and crystal geometry

Across 7,428 held-out conformer pairs, DisorderNet predicts relative occupancies with a mean absolute error (MAE) of 0.0758 and identifies the major conformer with 86.0% accuracy (**Fig. 2a**, Supplementary Figs. 4–5 and Supplementary Tables 3–6). The model outperforms XGBoost[27] based on molecular and periodic geometric descriptors, as well as a neural network using isolated molecular structures. Including the surrounding crystal environment improves both occupancy prediction and conformer identification. The predicted occupancies also show close agreement with the experimental averages across occupancy bins, with an expected calibration error of 0.0058 (**Fig. 2b**). These results show that molecular geometry and the surrounding crystal environment provide complementary information about conformational preferences.

Restraints used in crystallographic refinement can affect the geometries of alternative positions[24,25]. We therefore compare conformers with closely matched bond-length deviations. DisorderNet retains a clear advantage over the isolated-molecule model in these subsets. Its performance also extends to complexes containing metals that occur infrequently in the training set. The contribution of the crystal environment is particularly clear for counterions and solvent molecules, whose relative orientations often depend on surrounding contacts. Two examples illustrate this effect (**Fig. 2c**): a silicon-containing spirocyclic compound (CSD refcode: TEVGEI) and a phosphanyl-substituted organoaluminium compound (CSD refcode: KUWBEL). In both crystals, the isolated-molecule model favours the alternative with lower experimental occupancy, whereas including the crystal environment restores the correct preference. These examples highlight the importance of considering molecular arrangements within their solid-state surroundings.

Temperature-dependent diffraction provides further information about competing molecular arrangements, including those associated with pedal motion[23]. Across 74 variable-temperature crystal families, the occupancy MAE is 0.0908 for the complete model and 0.0863 for the model without an explicit temperature input. Changes in crystal geometry therefore carry useful information about temperature-dependent occupancy. The 1:2 cocrystal of cyclobutane-1,2,3,4-tetracarboxylic acid and (*E*)-1,2-bis(pyridin-4-yl)ethene (CSD refcode family: CEVPOK) provides a representative example across five temperatures (**Fig. 2d**)[28]. Between 156 and 298 K, the major occupancy of the disordered alkene-containing molecule decreases from 0.85 to 0.68. Given the crystal structure measured at each temperature, DisorderNet follows the experimental trend with an MAE of 0.010. The isolated-molecule model shows larger deviations at higher temperatures. These results further illustrate the connection between molecular geometry, crystal packing and experimentally observed occupancies.

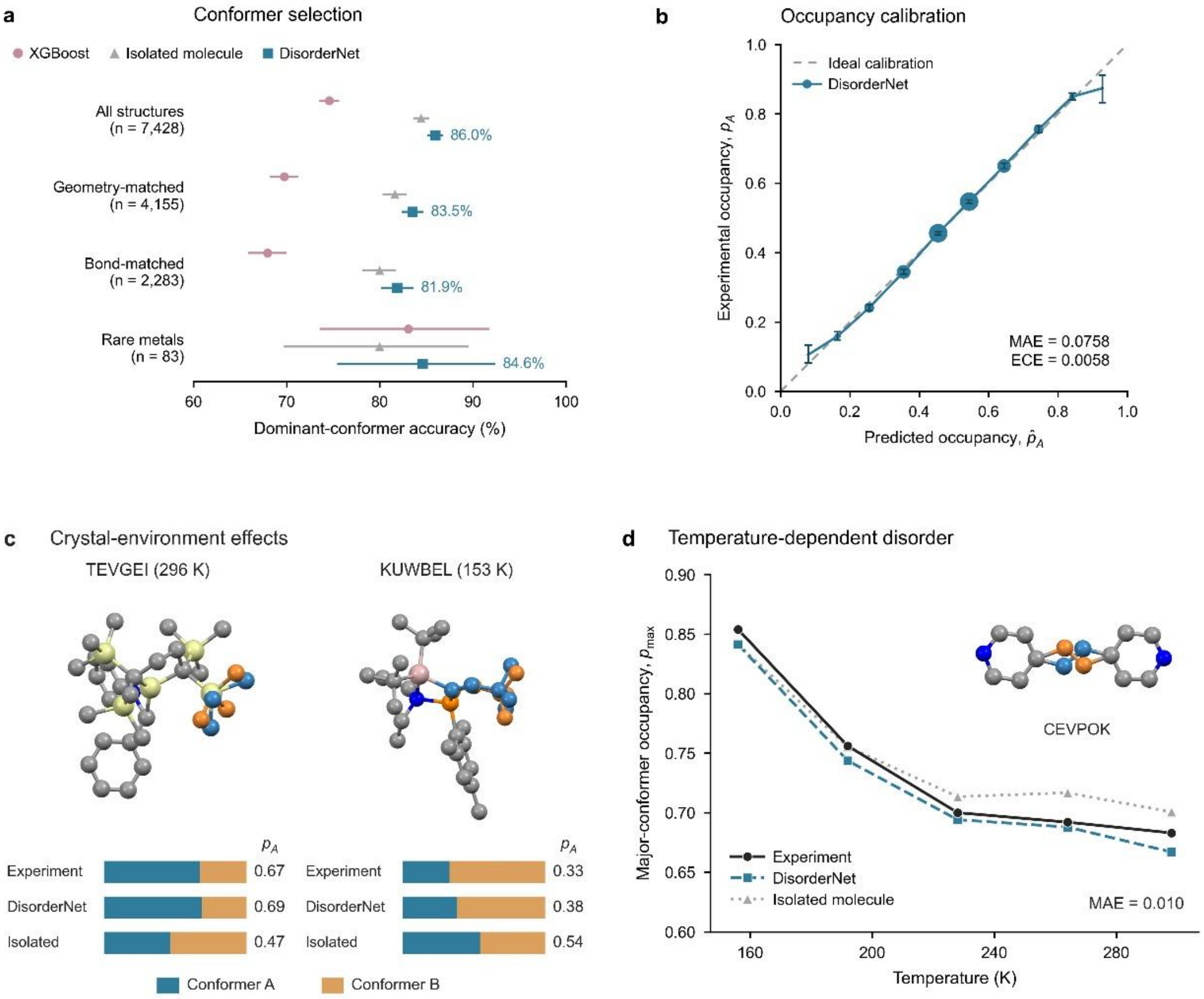

**Fig. 2 | Learning conformational preferences in molecular crystals. a,** Dominant-conformer identification by XGBoost, the isolated-molecule model and DisorderNet with the surrounding crystal environment. Geometry-matched and bond-matched subsets restrict differences in mean bond-length deviations between conformers to 0.015 Å and 0.005 Å, respectively. Rare metals occur in fewer than 100 training structures. **b,** Calibration of predicted occupancies for 7,428 held-out conformer pairs. Circle areas are proportional to the number of samples in each bin. The dashed line indicates perfect calibration. Error bars in a and b represent 95% bootstrap confidence intervals. **c,** Crystal-environment effects on conformational preferences in a silicon-containing spirocyclic compound (CSD refcode: TEVGEI) and a phosphanyl-substituted organoaluminium compound (CSD refcode: KUWBEL). Blue and orange denote conformers A and B, respectively. Stacked bars compare experimental and predicted occupancies. **d,** Temperature-dependent conformer occupancies in the 1:2 cocrystal of cyclobutane-1,2,3,4-tetracarboxylic acid and (*E*)-1,2-bis(pyridin-4-yl)ethene (CSD refcode family: CEVPOK). Predictions use crystal structures measured at five temperatures between 156 and 298 K. The inset shows the disordered molecule.

## 2.3 Conformational selection across crystal environments

We next asked whether local competition learned from disorder transfers to fully ordered crystals. CrystalSwitch-Bench groups structures in which the same molecular host adopts alternative configurations in different salts, solvates, cocrystals or metal complexes. For each family, the model scores both candidate configurations in each known crystal environment and ranks the environments favouring either state. No further training is performed on these families. Across 288 families and 1,620 environments, the family-level Top-1 ranking score is 94.1%, compared with 89.2% for a minimum-distance baseline and 89.1% for van der Waals scoring (**Fig. 3a,** Supplementary Figs. 6–8 and Supplementary Tables 7–9). The corresponding accuracy for selecting the observed conformer within an individual environment is 83.7%, a separate measure of the same predictions.

The role of candidate geometry was assessed by transferring conformer templates between environments and by generating candidates from molecular connectivity. With templates obtained from other environments, the Top-1 score is 86.0% across 118 families, close to the steric baselines. With de novo candidates optimized using the MMFF94 force field[29], DisorderNet reaches 85.1% across 121 families and 694 environments, compared with 80.2% for van der Waals scoring and 78.5% for minimum distance. The per-environment conformer accuracy in this setting is 77.4%. Thus, the learned representation is especially useful when candidate conformations deviate from their crystallographic geometries. All three settings retain the target crystal packing and the host alignment frame, defining an application in conformer scoring within known structural environments.

Conformational retention provides a complementary test. Across 102 families that retain the observed conformation in 447 environments, the false-reversal rate is 10.8% for DisorderNet and 27.5% for minimum-distance scoring (**Fig. 3b**). Requiring a selectivity-score magnitude above 0.3 reduces the DisorderNet rate to 2.0%, with a corresponding reduction in sensitivity to weak switches. The combined selection and retention benchmarks therefore assess both recognition of environmental changes that accompany switching and preservation of preferences across environments that do not.

Drug crystals illustrate the chemical scope of this approach. Across ten norfloxacinium salts, DisorderNet distinguishes alternative orientations of the ethyl group relative to the quinolone core (**Fig. 3c**). Norfloxacinium 2-amino-3-carboxybenzoate monohydrate (CSD refcode: HIGSUN) and norfloxacinium 2-thiobarbiturate hexahydrate (CSD refcode: ENEKOA) have different ionic and hydration environments and show opposite predicted conformational preferences[30,31]. In ten piroxicam cocrystals, the model distinguishes alternative arrangements of the carboxamide–pyridyl group (**Fig. 3d**). The piroxicam–1-hydroxy-2-naphthoic acid cocrystal (CSD refcode: DIKCOQ) contains neutral piroxicam, whereas the piroxicam–2-aminobenzoic acid cocrystal (CSD refcode: CEKMIQ) contains its zwitterionic form[32,33]. Such changes in molecular arrangement and protonation illustrate how different crystal environments support distinct structural states. These examples extend the application of disorder-derived learning from local occupancy prediction to conformational selection in ordered molecular crystals.

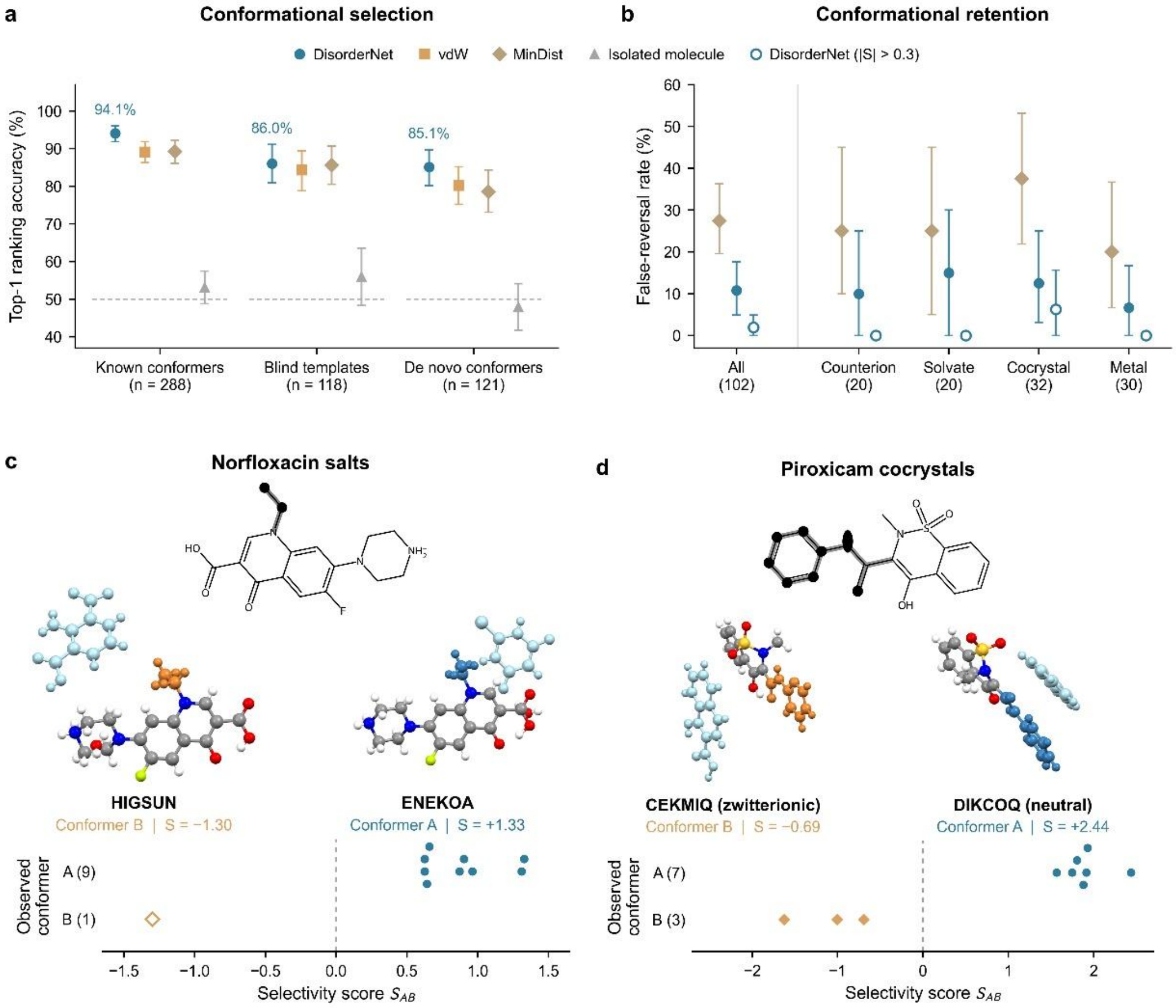

**Fig. 3 | Predicting crystal-environment-dependent conformational selection in unseen crystals.** **a,** Family-level top-1 accuracy for ranking crystal environments that favour each candidate conformer using known conformers, cross-environment templates and de novo force-field conformers. **b,** False-reversal rates across 102 unseen families that retain the same dominant conformer despite changes in crystal environment. Open circles denote predictions evaluated with a selectivity-score magnitude greater than 0.3. Error bars in **a** and **b** represent 95% bootstrap

confidence intervals. **c,** Conformational selection in norfloxacinium salts. Representative structures are norfloxacinium 2-amino-3-carboxybenzoate monohydrate (HIGSUN) and norfloxacinium 2-thiobarbiturate hexahydrate (ENEKOA). Scores are shown for ten salts, including nine evaluated using cross-environment templates. The open diamond denotes the remaining case. **d,** Conformational selection in piroxicam cocrystals with 2-aminobenzoic acid (CEKMIQ) and 1-hydroxy-2-naphthoic acid (DIKCOQ). Scores are shown for ten unseen cocrystals. In **c** and **d**, blue and orange denote conformers A and B, respectively. Positive selectivity scores favour conformer A, whereas negative scores favour conformer B.

## 2.4 Local contacts and collective packing shape selectivity

Conformational preferences in molecular crystals reflect both local intermolecular contacts and collective packing. Hydrogen bonds and aromatic interactions can contribute to these preferences in different ways[9]. To compare their influence on DisorderNet, we remove equal numbers of polar, aromatic and randomly selected contacts across 895 crystal environments (**Fig. 4a,** Supplementary Fig. 9 and Supplementary Table 10). The mean change in the predicted selectivity score is 1.55 times larger for polar contacts than for aromatic contacts, with a difference of nearly fourfold in metal-containing systems. Direct chemical partners also produce a larger mean response per matched contact than surrounding host molecules. However, host molecules are more numerous, and their collective effect can be substantial. Sulfaguanidine, for example, is known to form a rich variety of solid forms[34]. In norfloxacinium 2-thiobarbiturate hexahydrate (ENEKOA), the predicted preference is more sensitive to the direct partner, whereas in sulfaguanidine methanol solvate (CSD refcode: BOKROM), it is more sensitive to surrounding host molecules (**Fig. 4c**). These comparisons distinguish local and collective contributions to the model's conformational predictions.

The importance of collective packing raises a practical question: how sensitive is conformational selection to changes in the surrounding crystal geometry? We examine this by introducing positional perturbations to neighbouring atoms (**Fig. 4b**). Across 121 molecular families, DisorderNet retains a ranking accuracy of 80.6% at a perturbation scale of 1 Å, compared with 91.3% for the original structures. At larger perturbation scales, the accuracy decreases and the advantage over van der Waals scoring is reduced. This behaviour reflects the dependence of conformational predictions on the geometry of intermolecular contacts. DisorderNet can accommodate modest changes in atomic positions, but reliable selection still requires a reasonable description of the crystal environment.

This dependence on crystal geometry becomes particularly important when the target packing is unknown. Using known host structures as fixed templates for new chemical partners gives limited ranking accuracy across 61 molecular families (Supplementary Fig. 10 and Supplementary Tables 11–12). Experimental structures reveal why fixed templates can be difficult to use in this setting. After alignment of the central molecular cores, the surrounding host arrangements often differ substantially between crystal forms (**Fig. 4d**). Across 288 switching families, the median of the family-median packing Chamfer distances is 2.05 Å, and 280 families (97.2%) have values greater than 1 Å. The superposition of the two piroxicam cocrystals with 1-hydroxy-2-naphthoic acid and 2-aminobenzoic acid (DIKCOQ and CEKMIQ, respectively) illustrates this change in packing. These results motivate combining conformational scoring with crystal structure prediction, allowing DisorderNet to evaluate molecular preferences in candidate crystal environments.

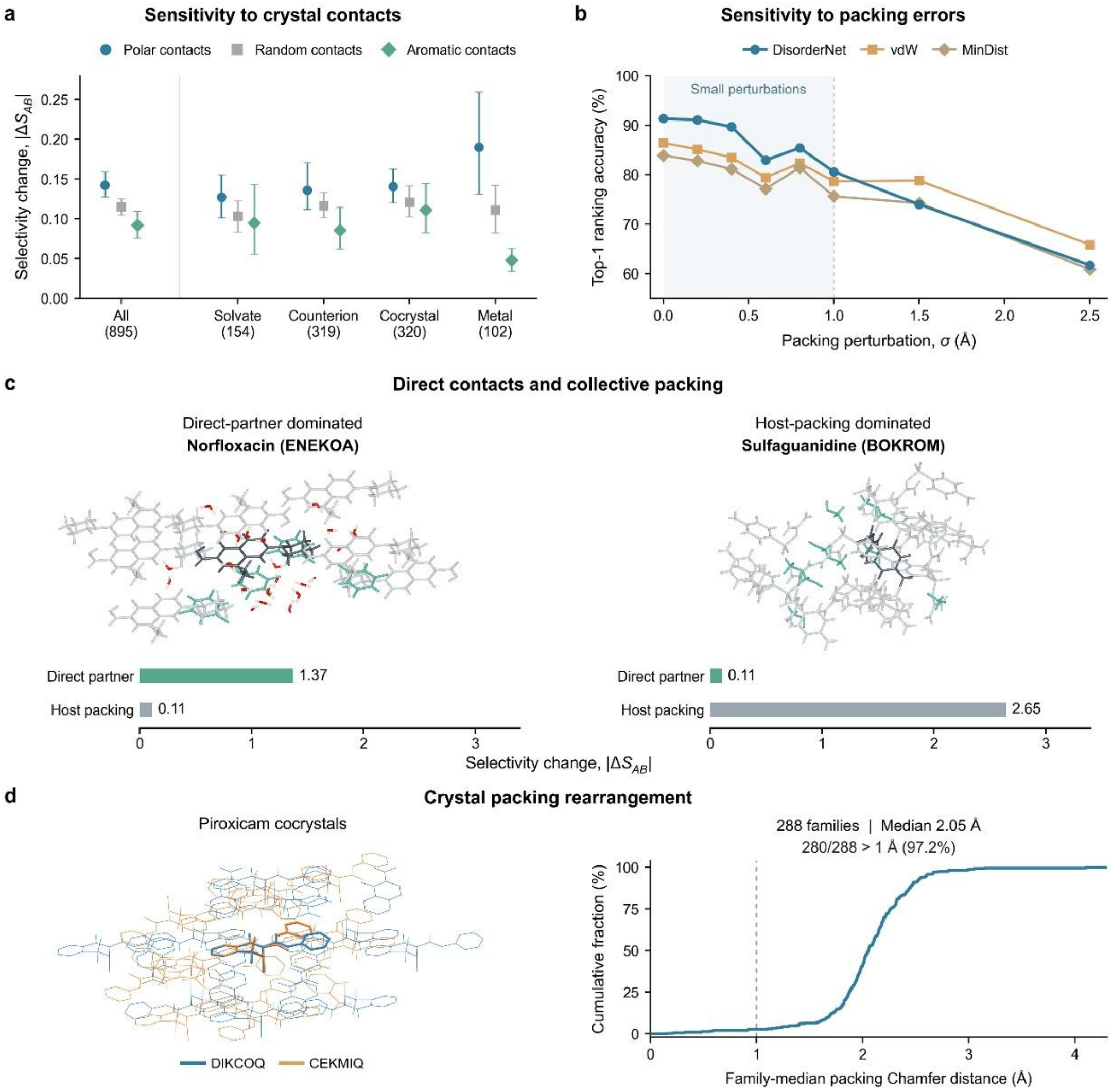

**Fig. 4 | Crystal contacts and packing constrain conformational selection.** **a,** Absolute changes in predicted conformational selectivity upon removal of equal numbers of polar, random and aromatic contacts across 895 crystal environments. Error bars indicate 95% bootstrap confidence intervals. **b,** Top-1 ranking accuracy under increasing positional perturbations of surrounding crystal atoms across 121 molecular families. The shaded region indicates perturbation scales of up to 1 Å. **c,** Representative crystal-packing motifs of norfloxacinium 2-thiobarbiturate hexahydrate (ENEKOA) and sulfaguanidine methanol solvate (BOKROM), illustrating contrasting sensitivities to direct chemical partners and surrounding host molecules. Bars show absolute changes in predicted selectivity upon removal of the respective groups. **d,** Superposition of host packing in piroxicam cocrystals with 1-hydroxy-2-naphthoic acid (DIKCOQ, blue) and 2-aminobenzoic acid (CEKMIQ, orange). The central molecular cores are aligned to compare their surrounding packing arrangements. The cumulative distribution of family-median packing Chamfer distances across 288 switching families shows a median of 2.05 Å, with 97.2% of families exceeding 1 Å.

## 2.5 Disorder-derived representations improve property learning

The paired-conformer results motivate a broader question: can information learned from disorder improve predictions for a single ordered structure? We tested this through thermal expansion, a bulk response that connects changes in crystal dimensions with molecular structure and packing[6,35]. We compared matched geometric-pretraining datasets and a subsequent joint-training strategy. Identical encoders learn geometric self-supervision from 59,491 ordered crystals or from 59,491 single-conformer structures extracted from disordered crystals. Starting from the disorder-derived geometric model, a third model continues pretraining with geometric self-supervision and atom-level disorder localization, using an auxiliary weight selected on the validation set. Each model is then fine-tuned on the same thermal-expansion labels (Supplementary Figs. 11–12 and Supplementary Tables 13–16).

Pretraining on disorder-derived structures improves volumetric predictions relative to matched ordered-crystal pretraining (**Fig. 5a**). On the 192-crystal post-2021 cohort, volumetric MAE decreases from 33.39 to 31.69 $MK^{-1}$. Joint geometry–disorder pretraining further reduces it to 30.11 $MK^{-1}$, a 9.8% reduction relative to ordered pretraining; at matched pretraining budget, extended disorder-only self-supervised learning captures much of the improvement, while explicit disorder supervision adds a further significant reduction on this post-2021 cohort ($p = 0.045$; Supplementary Table 13). On the 210-crystal high-quality benchmark, the corresponding errors are 30.65, 28.84 and 27.35 $MK^{-1}$. On the additional 69-crystal holdout, disorder-derived and joint pretraining give nearly identical errors of 42.33 and 42.32 $MK^{-1}$. These comparisons support the value of disorder-derived training structures and show that continued joint pretraining can further improve performance in some cohorts.

Combining the two objectives is consequential. Training only on local disorder targets did not reproduce the thermal-expansion gains of geometric self-supervision. Reported alternative positions involve a minority of the atoms, whereas the property task depends on the structure of the crystal as a whole. Maintaining a geometric learning objective therefore provides information complementary to the local disorder labels. Learning from both global geometry and local disorder provides a useful representation for thermal-expansion prediction.

The same representations improve learning when property labels are scarce (**Fig. 5b**). With 10% and 25% of the training labels, the joint model gives volumetric errors of 32.23 and 31.45 $MK^{-1}$ on the post-2021 cohort, compared with 33.05 $MK^{-1}$ for a randomly initialized model trained on all labels. The disorder-derived geometric model reaches 32.03 $MK^{-1}$ at 25% of the labels. These results demonstrate improved label efficiency within the benchmark and motivate the use of structural pretraining when temperature-dependent measurements are available for only a limited set of compounds.

The case studies show closer agreement for volumetric expansion than for strong directional contraction. For N,N′-bis(2-nitrobenzylidene)ethylenediamine (CSD refcode: DAYPUP02), DisorderNet reproduces the predominantly positive expansion profile and predicts a volumetric coefficient of 184.4 $MK^{-1}$, compared with 189.3 $MK^{-1}$ experimentally (**Fig. 5c**). For the salt of N,N-dimethylurea and 3,5-dinitrobenzoic acid (CSD refcode: GUZXAD), the predicted and experimental volumetric coefficients are 193.5 and 198.5 $MK^{-1}$, respectively, whereas the minimum principal coefficient is underestimated in magnitude (−3.0 versus −54.3 $MK^{-1}$ experimentally; **Fig. 5d**). For the anthracene–decafluoroanthracene cocrystal (CSD refcode: JENKEV01), the predicted minimum principal coefficient is positive (11.5 $MK^{-1}$), despite the experimental value of −35.1 $MK^{-1}$ (**Fig. 5e**). The benefits of disorder-derived learning are most evident in volumetric expansion and label efficiency. Strong directional contraction remains more difficult to predict, reflecting the additional complexity of anisotropic crystal responses[7].

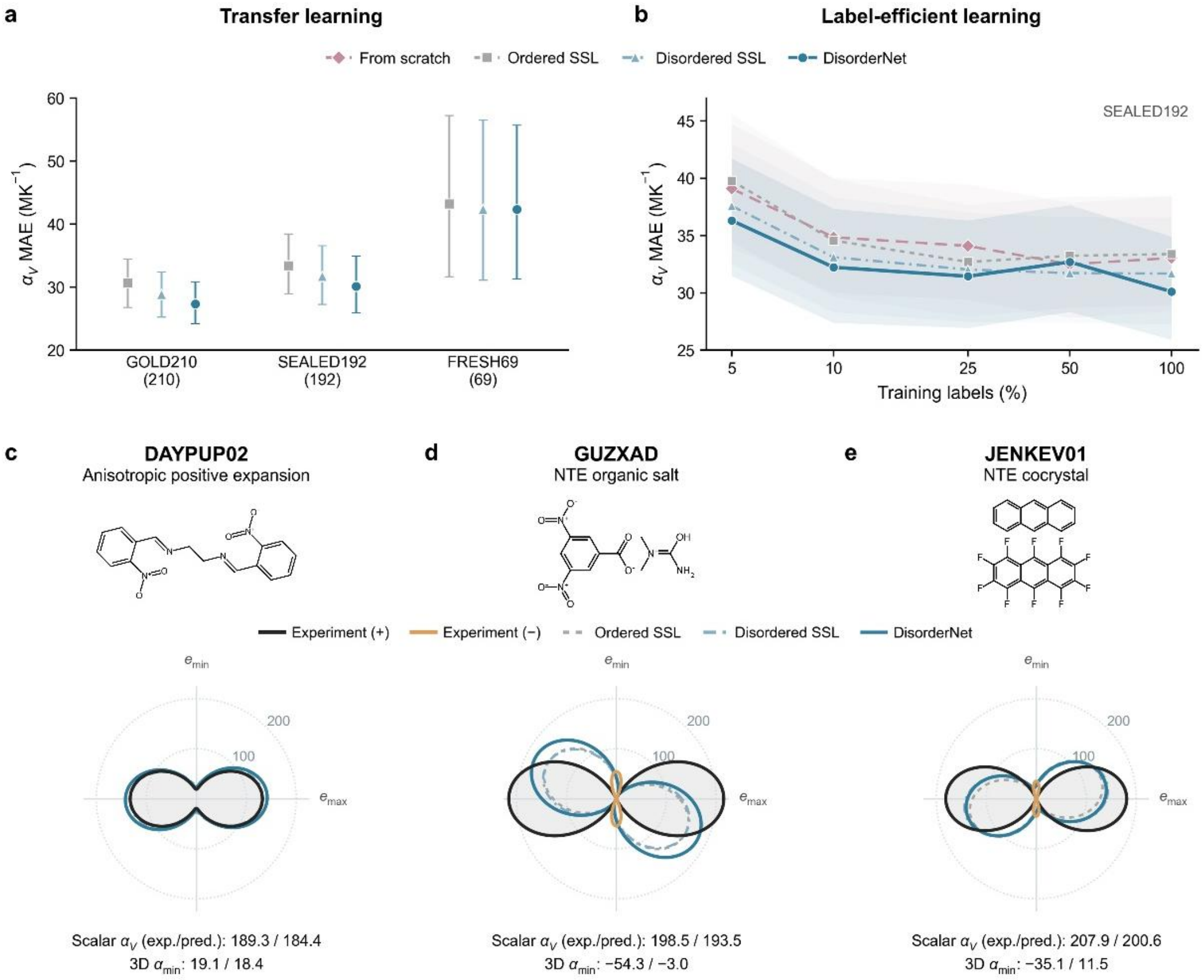

**Fig. 5 | Transferable crystal representations learned from disorder. a,** Prediction of volumetric thermal expansion across three held-out test sets using models trained from scratch, self-supervised learning (SSL) on ordered and disordered crystals, and joint geometry–disorder pretraining (DisorderNet). Error bars indicate 95% confidence intervals. **b,** Prediction errors on SEALED192 as a function of the fraction of labelled training data. Shaded bands indicate 95% confidence intervals. **c–e,** Directional thermal expansion in three molecular crystals: N,N′-bis(2-nitrobenzylidene)ethylenediamine (DAYPUP02) with anisotropic positive expansion (**c**), the salt of N,N-dimethylurea and 3,5-dinitrobenzoic acid (GUZXAD) with negative linear thermal expansion (**d**), and the anthracene–decafluoroanthracene cocrystal (JENKEV01) with negative linear thermal expansion (**e**). Polar plots show the magnitude of directional expansion in the plane defined by the experimental maximum and minimum principal axes. Black and orange denote positive and negative experimental expansion, respectively. Values below each plot compare volumetric coefficients from the scalar prediction head and minimum principal coefficients from the tensor prediction head with their experimental counterparts.

## 2.6 Prioritizing ordered crystals with structural diversity

A single ordered structure can also be used to prioritize compounds for further solid-form investigation. We ranked 24,840 ordered organic crystals by their predicted mean atom-level disorder propensity. Against the presence of a disordered member of the same CSD family, the top 1% of this ranking is enriched 5.64-fold, compared with 1.41-fold for the bond-flexibility baseline (**Fig. 6a,** Supplementary Figs. 13–14 and Supplementary Tables 17–20). At the top 5%, both approaches reach 3.10-fold enrichment. The model's advantage is therefore concentrated near the top of the ranking, the region most relevant when only a small number of candidates can be examined.

Candidate sets selected before verification were then assessed using additional CSD evidence, excluding the sibling labels used in the initial screening benchmark (**Fig. 6b**). Documented disorder or polymorphism was found for 36 of 97 evaluable model candidates (37.1%), compared with 12 of 100 matched random candidates (12.0%) and 22 of 99 geometric candidates (22.2%). These are retrospective retrieval rates for recorded structural diversity. In the complementary blinded literature assessment, the hit counts were 2 of 30, 1 of 30 and 2 of 30, respectively. Literature hit rates were similar between cohorts, whereas the independent CSD comparison resolved an enrichment of the model-ranked candidates.

The selected chemistry helps explain why the rankings are complementary (**Fig. 6c**). The geometric baseline favours compounds with many acyclic single bonds, whereas DisorderNet also selects fused aromatic systems and other molecules with few such bonds. In the low-ratio subset, defined using the CCDC bond descriptor, independent CSD verification rates are 42.2% for model-selected candidates and 12.8% for matched random controls. The corresponding rates among molecules with a zero descriptor count are 46.4% and 19.3%. These results show that crystal-based learning identifies compounds with structural diversity beyond those selected by a simple measure of molecular flexibility.

Predicted occupancy entropy provides a complementary measure of potential structural diversity. We evaluate this quantity using ordered low-temperature crystal structures while fixing the model temperature input at 200 K (**Fig. 6d**). On the 40-structure plastic-crystal subset derived from TetraPlastiC[36], the area under the receiver operating characteristic curve (AUROC) is 0.714. The corresponding values are 0.550 for the low-temperature positive–unlabelled subset of Pumolecules[37] and 0.517 for the broader CSD transition benchmark. Measurement temperature alone gives an AUROC of 0.748 on the full PUmolecules dataset, showing the importance of measurement conditions in phase-transition screening. Predicted occupancy entropy is therefore more closely associated with plastic-crystal behaviour in the selected cohorts than with general solid–solid transitions.

The selected compounds illustrate the chemical diversity of the screening results (**Fig. 6e**). The DisorderNet candidates include nateglinide (CSD refcode: FEWNUT), a drug with documented polymorphism[38], the fused aromatic hydrocarbon dibenzo[cde,opq]rubicene (CSD refcode: XOSLUP), which forms two crystal modifications[39], and thermosalient 1,2,4,5-tetrabromobenzene (CSD refcode: TETBBZ02)[40]. The latter two highlight the importance of solid-form diversity even in molecules with limited internal flexibility. The matched random set includes o-carborane (CSD refcode: SEGRAB), a cage molecule with reported orientational dynamics and solid-state transitions[41]. The geometric baseline selects hexa-tert-butyldisilane (CSD refcode: DIVKIC03), for which a low-temperature crystal modification has been reported[42]. Together, these examples illustrate how different screening approaches identify distinct classes of molecular crystals for further solid-form investigation.

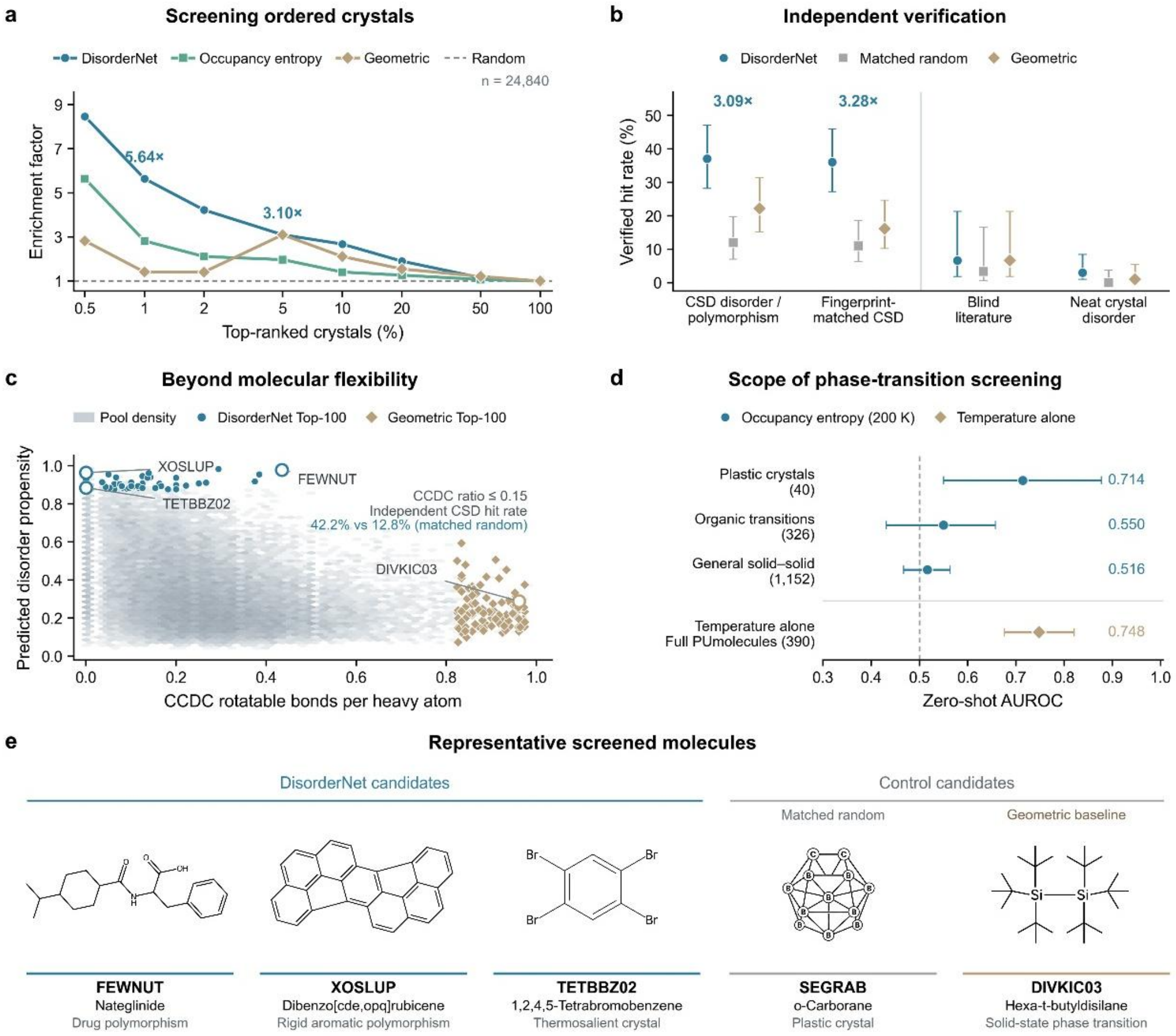

**Fig. 6 | Screening ordered crystals for hidden structural diversity. a,** Zero-shot screening of 24,840 ordered crystals for experimentally reported disordered structures within the same CSD families. The dashed line denotes random screening. **b,** Verification of selected candidates against additional CSD records and blinded literature searches. Error bars indicate 95% Wilson confidence intervals. **c,** Predicted disorder propensity as a function of the number of rotatable bonds per heavy atom, as defined by CCDC. The density map represents the complete screening pool, with the top 100 candidates from DisorderNet and geometric screening highlighted. Among molecules with rotatable-bond ratios of 0.15 or less, the verified hit rate is 42.2% for DisorderNet and 12.8% for matched random controls. **d,** Zero-shot screening of plastic crystals and solid–solid phase transitions using predicted occupancy entropy at a fixed input temperature of 200 K. Measurement temperature alone is evaluated separately on the full PUmolecules cohort. Error bars indicate 95% bootstrap confidence intervals. **e,** Representative DisorderNet candidates: nateglinide (FEWNUT), dibenzo[cde,opq]rubicene (XOSLUP) and 1,2,4,5-tetrabromobenzene (TETBBZ02). Control candidates include o-carborane (SEGRAB) from matched random screening and hexa-tert-butyldisilane (DIVKIC03) from geometric screening.

## 3. Conclusion

Crystallographic disorder provides a distinct source of experimental information for learning molecular crystals. In addition to recording atomic positions, it describes alternative molecular arrangements and their relative occupancies within a common crystal environment. By learning from these observations, DisorderNet connects local structural preferences with several broader problems in crystal science. It predicts conformational selection in ordered crystals, improves thermal-expansion prediction and identifies compounds with additional solid-form diversity. These results demonstrate the value of experimental disorder beyond its traditional role in crystal structure determination.

The applications of DisorderNet also suggest new ways to combine experimental structures with computational methods. Conformational scoring can be coupled with crystal structure prediction and machine learning interatomic potentials[15,17] to evaluate molecular preferences in candidate packings. Disorder-derived pretraining can support property prediction when experimental data are limited. The screening of ordered crystals also offers a way to select compounds for further study by variable-temperature diffraction, calorimetry and spectroscopy. These approaches bring structural learning closer to practical questions in crystal engineering and materials chemistry.

More broadly, experimental crystal databases contain information beyond individual atomic arrangements. Resolved disorder, atomic displacement parameters and variable-temperature structures provide complementary views of solid-state behaviour[13,23]. Learning from these observations may extend the role of crystallographic databases from structural description to the study of molecular preferences, material responses and solid-form diversity. Crystallographic disorder thus represents a rich experimental resource for connecting molecular structure with the behaviour of crystalline materials.

## 4. Methods

**Dataset curation and splitting.** Structures were extracted from version 2025.3 of the Cambridge Structural Database (CSD)[12]. Eligible records were non-polymeric crystals with resolved alternative configurations; structures with masked or SQUEEZE-treated solvent regions[43] were excluded. Within each disorder assembly, alternatives were required to share the same heavy-atom elements and covalent graph. Alignment used ordered-atom anchors, local symmetry-flip matching and component graph isomorphism. Atomic coordinates, occupancies, unit-cell matrices and space-group symmetry operations were retained. The paired benchmark used single-assembly, two-state examples passing the geometry and metadata criteria, including near-equal-occupancy cases. Full inclusion criteria, dataset distributions and sample counts are reported in Supplementary Note 1, Supplementary Figs. 1–3 and Supplementary Tables 1–2.

Entries sharing a refcode family, non-empty publication DOI or molecular graph hash were joined into connected groups and assigned to training, validation and test partitions in an 80:10:10 ratio. The graph identifier used five rounds of Weisfeiler–Lehman hashing[44]. All records belonging to a connected group were assigned together. Candidate slots were randomized, and the paired model was constructed to obey conformer-exchange antisymmetry. Geometry-control subsets restricted the difference in mean covalent bond-length deviation between alternatives to below 0.015 Å or 0.005 Å. These subsets control the specified summary of bond geometry. Downstream benchmark overlaps were screened using the same identifiers for the relevant pretraining and supervised-training sets.

**Paired-conformer model.** Each crystal environment is built as a periodic three-dimensional graph containing the target molecule and all ordered heavy atoms within a 6.0 Å cutoff, distinguishing covalent bonds, intramolecular pairs, and periodic intermolecular contacts. Competing conformers $A$ and $B$ share the exact same periodic environment $\mathcal{E}$ and pass through a shared 4-layer SE(3)-equivariant PaiNN encoder[26] (hidden dimension 128, 32 Bessel radial basis functions, 6.0 Å cutoff). For every aligned atom $i$, the network computes scalar and vector feature differences, $\Delta \mathbf{h}_i = \mathbf{h}_i^A - \mathbf{h}_i^B$ and $\Delta \mathbf{v}_i = \mathbf{v}_i^A - \mathbf{v}_i^B$, together with the displacement norm $\| \Delta \mathbf{r}_i \|$ and a continuous embedding of the crystal measurement temperature $T$. Pairwise scoring maps these features to a raw logit $g_\theta(A, B, \mathcal{E}, T)$. Exact exchange antisymmetry is enforced directly in the occupancy predictor via

$$S_{AB}(\mathcal{E}, T) = \frac{1}{2} \left[ g_\theta(A, B, \mathcal{E}, T) - g_\theta(B, A, \mathcal{E}, T) \right], \quad \hat{p}_A = \sigma(S_{AB})$$

guaranteeing $\hat{p}_A + \hat{p}_B \equiv 1$ and $S_{AB} \equiv -S_{BA}$. Models were trained using soft binary cross-entropy against experimental site occupancies with AdamW[45] (learning rate $3 \times 10^{-4}$, weight decay $10^{-5}$, linear warmup, cosine decay, early stopping patience 15) and combined as a 3-seed ensemble.

**Single-structure pretraining.** The single-structure models used the same PaiNN backbone design as the paired model. Their inputs contained one configuration and omitted disorder indicators, alternative coordinates and experimental occupancies. Matched geometric pretraining used 59,491 ordered structures or 59,491 single-conformer structures obtained from disordered crystals. Chemical and crystallographic descriptors were used to match the two training distributions. The geometric objectives were coordinate denoising, with Gaussian noise scales drawn uniformly from 0.05 to 0.30 Å, and masking of 15% of central-atom types. The joint model was initialized from the disorder-derived geometric-pretraining checkpoint and continued training with atom-level disorder localization added to the geometric objectives. The auxiliary weight of 0.3 was selected using the thermal-expansion validation set.

The disorder predictor was trained separately using atom-level localization, displacement magnitude, occupancy-weighted configurational covariance, normalized occupancy entropy and selectivity distillation. The covariance target for atom i was

$$\boldsymbol{C}_{\mathrm{i}} = \sum\nolimits_{k} p_{\mathrm{k}} (\boldsymbol{r}_{\mathrm{ik}} - \bar{\boldsymbol{r}}_{\mathrm{i}})(\boldsymbol{r}_{\mathrm{ik}} - \bar{\boldsymbol{r}}_{\mathrm{i}})^{\mathrm{T}}$$

$$\bar{\boldsymbol{r}}_{\mathrm{i}} = \sum\nolimits_{k} p_{\mathrm{k}} \boldsymbol{r}_{\mathrm{ik}}$$

where $p_{\mathrm{k}}$ is the normalized occupancy of alternative k and the mean position is occupancy weighted. For two states this reduces to $p_{\mathrm{A}} \, p_{\mathrm{B}} \, \boldsymbol{\Delta r}_{\mathrm{i}} \, \boldsymbol{\Delta r}_{\mathrm{i}}^{\mathrm{T}}$. The normalized entropy target was $-\frac{\sum_{k} p_{\mathrm{k}} \ln(p_{\mathrm{k}})}{\ln(K)}$, where K is the number of alternatives. Localization training accounted for the incompleteness of reported disorder annotations. The mean predicted atom-level localization score was used for ordered-crystal screening, and the entropy output was evaluated separately for phase-transition association. Loss definitions, weighting, hyperparameters and matched-data descriptors are specified in Supplementary Note 2, Supplementary Fig. 11 and Supplementary Tables 2, 13 and 21.

**Conformer selection and retention benchmarks.** CrystalSwitch-Bench comprised host families with multiple ordered crystal environments and alternative observed host configurations. Each candidate pair was evaluated in each environment. The known-conformer setting used crystallographic conformer templates; the blind-template setting used conformers from other environments; the de novo setting used candidates generated from molecular connectivity with RDKit[46] and optimized using MMFF94[29]. Candidates were positioned using the rigid host core in the target packing. The target crystal environment was retained in these three settings. Benchmark families did not overlap paired-model training by refcode family, publication DOI or molecular graph.

Family-level Top-1 ranking summarizes whether the environments ranked most strongly for each candidate contain that observed conformer. Scores were symmetrized over the two alternatives, and equal-score ties were averaged after rounding to a precision of $10^{-5}$. Per-environment accuracy separately measures whether the preferred candidate matches the observed configuration. Retention controls comprised families that retain the same observed configuration across multiple environments, evaluated against an alternative conformer. False reversals were assessed at the default score threshold and with an additional magnitude requirement of $|S_{\mathrm{AB}}| > 0.3$. Supplementary Notes 3 and 7, Supplementary Figs. 6–8 and Supplementary Tables 7–9 report candidate construction, family sizes and the complete metric definitions.

**Contact sensitivity and packing geometry.** Contact sensitivity was the absolute selectivity-score change following removal of a specified group of contacts or atoms. Direct-partner and host-packing groups were compared, as were polar, aromatic and random contacts within 4.5 Å. Equal-count comparisons were averaged over five random subsamples per environment. The perturbations quantify model sensitivity to the removed environment. For packing robustness, isotropic Gaussian shifts with scales from 0.2 to 2.5 Å were applied to surrounding packing atoms while retaining the target conformers.

Experimental packing differences were assessed after Kabsch alignment[47] of the central rigid host cores. Chamfer distances compared the surrounding host-atom point sets, and the distribution in Fig. 4d summarizes the median distance within each family. This metric and the Gaussian perturbation parameter describe different geometric comparisons. In the packing-withheld partner benchmarks, target structures were excluded from the inputs. Partner candidates generated from two-dimensional molecular structures were inserted into one or two known host templates and optimized by six-degree-of-freedom relaxation with Lennard-Jones and Coulomb terms. Detailed definitions, packing-shift distributions and both template settings are reported in Supplementary Note 3, Supplementary Figs. 9–10 and Supplementary Tables 10–12.

**Thermal-expansion data and prediction.** Thermal-expansion data were assembled using the temperature-dependent crystal families curated by Bond[6] and corresponding records in CSD 2025.3. Principal-axis strain analysis provides a means of determining thermal expansion from changes in unit-cell geometry[48]. Here, thermal-expansion tensors were reconstructed using Hencky logarithmic strain and crystal point-group symmetrization. These recalculated tensors, rather than a published set of Hencky tensors, supplied the training targets. Data partitions were grouped by refcode family, publication and molecular graph. Fine-tuning used 4,723 training examples. The evaluations in Fig. 5 comprise the 210-structure high-quality benchmark, a 192-structure post-2021 cohort and an additional 69-structure holdout. The joint-pretraining weight was chosen using validation performance. Tensor reconstruction, source identities, reference-structure selection, fitting criteria and full tensor benchmarks are listed in Supplementary Notes 4 and 6, Supplementary Figs. 11–12 and Supplementary Tables 13–16.

Thermal-expansion models used two readout heads: an invariant head predicting the volumetric and three principal coefficients, and an equivariant symmetric tensor head projected onto the crystal point-group symmetry. Fine-tuning used AdamW, cosine learning-rate decay and three-model ensembles. The volumetric coefficient reported in Fig. 5 is taken from the scalar head; directional curves and minimum eigenvalues are calculated from the tensor head. The two predictions were not constrained to share an exact trace. Directional expansion was evaluated as $\boldsymbol{n}^{\mathrm{T}}\boldsymbol{\alpha}\boldsymbol{n}$ in the plane spanned by the experimental minimum and maximum principal axes. Negative experimental values are distinguished by colour in the magnitude plots. Label-efficiency comparisons used family-grouped training subsets containing 5%, 10%, 25%, 50% or 100% of the labels.

**Ordered-crystal screening and transition cohorts.** We screened 24,840 ordered organic crystals not used in pretraining and ranked them by their mean predicted atom-level disorder propensity. Enrichment was measured by the frequency of known disordered forms within the same CSD families. The geometric comparison used the CCDC rotatable-bond count per heavy atom, including terminal acyclic single bonds. The top 100 candidates from each ranking were compared with randomly selected crystals matched for molecular size, measurement temperature and the bond descriptor. Additional disorder or polymorphism records were sought in the CSD, excluding the records used to define the screening labels. The model, random and geometric groups contained 97, 100 and 99 evaluable entries, respectively. A blinded literature search examined 30 compounds from each group. Phase-transition analyses used ordered low-temperature structures from TetraPlastiC[36] (40 structures), Pumolecules[37] (326 structures) and a separate CSD collection (1,152 structures). PUmolecules contains compounds with known transitions and unlabelled compounds. For entropy-based screening, the model temperature input was fixed at 200 K while retaining the measured crystal structures. Measurement temperature was also assessed as a separate predictor in the full 390-entry PUmolecules collection. Compound selection, matched-pair statistical tests, phase-transition audits and crystallographic records are provided in Supplementary Notes 5 and 8, Supplementary Figs. 13–14 and Supplementary Tables 17–20 and 22.

**Statistical analysis.** All 95% confidence intervals for occupancy MAE, selection accuracy, contact sensitivity and phase-transition AUROC are computed via 2,000 cluster- or family-level bootstrap resamples so correlated crystals within the same family are resampled together, whereas canonical thermal-expansion comparisons and 1:1 covariate-matched screening comparisons use 10,000 paired bootstrap resamples (Supplementary Note 7). Binary verification hit rates are reported with 95% Wilson score confidence intervals[49]. Model comparisons use two-sided paired cluster- or family-level bootstrap tests, overall cohort enrichment differences use one-sided Fisher exact tests, and 1:1 matched-pair screening comparisons additionally report exact two-sided McNemar tests[50] (Supplementary Table 18).